\documentclass[
    aps,
    prl,
    reprint,
    floatfix,
    superscriptaddress,
    amsmath,
    amssymb
]{revtex4-2}

\usepackage{amsmath,amssymb,amsfonts,amsthm,bm,mathtools}
\usepackage{graphicx}
\usepackage{dcolumn}
\usepackage{booktabs}
\usepackage{multirow}
\usepackage{makecell}
\usepackage{enumitem}
\usepackage{xcolor}

\usepackage[
    colorlinks=true,
    linkcolor=blue,
    filecolor=magenta,
    urlcolor=blue,
    citecolor=blue
]{hyperref}

\begin{document}

\title{Multi-domain Local Learning in Physical Networks from Excess Entropy Production}

\author{Sagi Senderovich}
\affiliation{Technion - Israel Institute of Technology, Faculty of Mechanical Engineering}

\author{Anna Zigelman}
\affiliation{Technion - Israel Institute of Technology, Faculty of Mechanical Engineering}

\author{Amir D. Gat}
\affiliation{Technion - Israel Institute of Technology, Faculty of Mechanical Engineering}

\begin{abstract}
Physical networks can learn through local adjustments of their constituent elements. Existing contrastive learning schemes exploit the variational structure of physical systems through quantities such as elastic energy or dissipated power. Many physical systems, however, support coupled transport across distinct domains, as in thermoelectric, electrokinetic, and thermodiffusive processes. Here, we establish a common thermodynamic formulation of local learning based on Prigogine's principle of minimum entropy production. Taking the excess entropy production between free and clamped steady states as the learning objective, with targets imposed through passive dissipative links, we show that its gradient with respect to each trainable parameter reduces exactly to a contrast of local quantities. Through Onsager reciprocity, the resulting learning rule encompasses both direct transport coefficients and the cross-coefficients coupling physical domains. We demonstrate this framework numerically in chemical and thermoelectric networks. In the latter, the transport domains are initially uncoupled, such that no adjustment of the direct transport coefficients can produce an electrical response to thermal inputs. Learning establishes the electrothermal coupling required to convert thermal inputs into prescribed electrical outputs, demonstrating that physical networks can learn not only transport within individual domains but also the interactions between them.
\end{abstract}

\maketitle

\section{Introduction}
Physical neural networks perform computation through the intrinsic behavior of their material substrate. When inputs are imposed on an electrical, mechanical, or optical network, the system's response at designated outputs constitutes the result of the computation \cite{momeni2025training}. Because internal parameters such as conductances or stiffnesses govern this response, the computational function can be modified by tuning them \cite{goodrich2015principle}. Such programmable networks offer a route to sensing devices and functional materials that process information in situ, with reduced reliance on the energy-intensive transfer of raw data to external digital processors \cite{mennel2020ultrafast,zhou2020near,kaspar2021rise}. In systems supporting several coupled physical processes, computation may further exploit the interactions between them, so that information introduced in one domain is processed and expressed in another \cite{mennel2020ultrafast,zhou2020near}.

Choosing parameters that produce a desired output often relies on external optimization based on a model of the network, measurements of its behavior, or a combination of both \cite{wright2022deep}. Model-based optimization is limited by the fidelity of the model, while measurement-based optimization requires reading out the network's state, computing parameter updates externally, and writing them back to individual elements. An alternative is to embed learning within the system itself, such that its elements adapt through the same local interactions that govern its computational response. This principle underlies emerging approaches to learning matter, ranging from unsupervised adaptation in driven systems \cite{Tero2010,HuCai2013,Keim2019} to supervised learning of prescribed input--output relations \cite{SternMurugan2023}. The central challenge in the latter is to determine how individual elements can adjust their parameters using only local quantities while improving a global learning objective.

Two-phase contrastive schemes, rooted in Boltzmann machine learning \cite{Ackley1985} and Contrastive Hebbian Learning \cite{Movellan1991,Movellan1993}, address this challenge by comparing a system's response in free and target-constrained states. Equilibrium Propagation \cite{ScellierBengio2017} and Coupled Learning \cite{Stern2021} leverage the variational structure of physical systems to relate this contrast to a descent direction for learning, and Coupled Learning has been realized in self-adjusting resistor networks \cite{Dillavou2022}. These realizations are formulated through system-specific quantities, such as elastic energy or electrical power dissipation, each describing a single domain. This leaves open whether local learning extends to systems in which distinct processes are coupled, and in particular whether the couplings themselves can be learned.

Near equilibrium, irreversible processes such as electrical conduction, heat transfer, and chemical diffusion are governed by linear irreversible thermodynamics, in which thermodynamic forces drive conjugate fluxes through an Onsager matrix \cite{Onsager1931a,Onsager1931b}. Its diagonal terms describe transport within individual domains, while its off-diagonal terms describe reciprocal couplings between them. The associated entropy production has two properties relevant to local learning: it decomposes into contributions from individual network elements, and, under appropriate boundary constraints, fixed transport coefficients, and Onsager reciprocity, it is minimized by the steady state, in accordance with Prigogine's principle of minimum entropy production \cite{Prigogine1947,KleinMeijer1954,deGrootMazur1962}. For a single-domain resistor network, the entropy production reduces to the dissipated power divided by the temperature, the physical cost used in coupled learning of resistor and flow networks. For coupled domains, it also contains the cross-coupling coefficients, suggesting a common foundation for local learning of both direct transport and the coupling between domains.

Here, we derive a local supervised learning rule directly from linear irreversible thermodynamics. We define the learning objective as the excess entropy production between the free steady state and a clamped state, in which the targets are imposed through passive dissipative supervisor links. By exploiting the variational structure of both states, we show that the gradient of this objective can be evaluated exactly from local quantities, yielding a decentralized learning rule that monotonically decreases the excess entropy production under quasistatic parameter evolution. We demonstrate the framework numerically in a chemical transport network and a thermoelectric network. In the latter, learning establishes electrothermal coupling in initially uncoupled wires, enabling the network to convert thermal inputs into prescribed electrical outputs. The framework thus extends the scope of local physical learning from adapting transport within individual domains to learning the interactions between them.
\section{Learning through Minimum Entropy Production}
\label{sec:general}
Consider a nonequilibrium physical network operating in the linear irreversible regime and capable of supporting multiple concurrent transport processes. The network's state is described by generalized potentials \(\mathbf v_i\in \mathbf V\) defined at each discrete node \(i\). For each edge \(e=e_{ij}\), connecting nodes \(i\) and \(j\), potential differences define a local thermodynamic-force vector
\begin{equation}
\label{eq:force}
    \mathbf x_e(\mathbf v_e)\in\mathbf X(\mathbf V),\quad \mathbf v_e:= \left[\mathbf v_i,\,\mathbf v_j\right]^\intercal,
\end{equation}
that drives the corresponding vector of edge fluxes \(\mathbf J_e\). In a linear irreversible regime, the fluxes and forces are linearly coupled via the phenomenological equations $\mathbf{J}_e = \mathbf{L}_e(\mathbf{k}) \mathbf{x}_e$, where $\boldsymbol \ell_e\in\mathbf{L}_e$ is the local Onsager response matrix and $\mathbf{k}$ represents the set of tunable physical parameters, such as electrical conductance in a resistor network or a chemical kinetic coefficient in a reacting network.

The diagonal entries of \(\mathbf L_e\) describe direct transport within each thermodynamic domain, whereas the off-diagonal entries describe multi-domain cross-couplings, such as thermoelectric or mechanochemical effects. These Onsager multi-domain terms are reciprocal, \(\mathbf L_e = \mathbf L_e^\intercal\), following from microscopic reversibility near equilibrium~\cite{Onsager1931a,Onsager1931b}. The system's corresponding entropy production is therefore
\begin{equation}
\label{eq:entropy prod}
    \Sigma(\mathbf{V}, \mathbf{k}) = \sum_e \mathbf{x}_e(\mathbf v_e)^\intercal \mathbf{L}_e(\mathbf{k}) \mathbf{x}_e(\mathbf v_e),
\end{equation}
with the second law requiring each edge to produce entropy at a nonnegative rate for any force across it:
\begin{equation}
\label{eq:semidefinite}
    \mathbf x_e^\intercal \mathbf L_e\, \mathbf x_e \ge 0,\;\forall\, \mathbf x_e
    \quad\Leftrightarrow\quad \mathbf L_e\succeq 0.
\end{equation}
The network is driven by prescribing the generalized potentials \(\mathbf V_{\mathcal I}\) of selected input nodes, so the remaining unconstrained node potentials \(\mathbf V_{\mathcal U}\) respond under the governing transport laws and conservation constraints, leading to a stationary \emph{free steady state} $\mathbf{V}^F$. According to Prigogine's principle of minimum entropy production~\cite{Prigogine1947,MaesNetocny2013}, this steady state minimizes entropy production under the imposed boundary conditions:
\begin{equation}
    S^F(\mathbf{k}) = \min_{\mathbf V_{\mathcal U}} \Sigma(\mathbf{V}, \mathbf{k}) \equiv \Sigma(\mathbf{V}^F,\mathbf k).
\end{equation}
The principle requires fixed Onsager coefficients and time-independent boundary values, under which the minimizer of \(\Sigma\) coincides with the steady state set by flux conservation at every unconstrained node.

To impose the targets, the network is coupled to a set of reservoirs held at the prescribed target values. Each target node $t \in \mathcal T \subset \mathcal U$ is connected to a reservoir at potential $\mathbf{V}_t^{*}$ through a supervisor link, which carries the thermodynamic force $\mathbf{x}_t^{s} = \mathbf{x}(\mathbf{v}_t, \mathbf{V}_t^{*})$, and the conjugate flux $\mathbf{J}_t^{s} = \mathbf{B}_t \mathbf{x}_t^{s}$. The supervisor response matrices $\mathbf{B}_t \succ 0$ are fixed and independent of the trainable parameters $\mathbf{k}$, so that the supervisor links take part in the physical relaxation but not in learning. Their entropy production is
\begin{equation}
    \Sigma_{\mathrm{sup}}(\mathbf{V}_{\mathcal T}) = \sum_{t \in \mathcal T} \mathbf{x}_t^{s\intercal} \mathbf{B}_t\, \mathbf{x}_t^{s},
    \label{eq:Sigma_sup}
\end{equation}
which is nonnegative and vanishes only when every target node is at its target value. Physically, the supervisor links are weak, non-trainable transport elements, such as valves to chemical reservoirs, resistors to voltage sources, or thermal contacts to heat baths, which are closed in the free phase and opened in the clamped phase.

With the supervisor links open, the network relaxes to the clamped steady state $\mathbf{V}^{C}$. The reservoirs act as additional boundary nodes with prescribed values, and the supervisor links obey the same linear transport laws as the network edges, so Prigogine's principle applies to the network and supervisor together. The clamped state therefore minimizes their total entropy production over the same unconstrained nodes as the free phase:
\begin{equation}
\begin{gathered}
    S^{C}(\mathbf{k}) = \min_{\mathbf{V}_{\mathcal U}} \big[ \Sigma(\mathbf{V},\mathbf{k}) + \Sigma_{\mathrm{sup}}(\mathbf{V}_{\mathcal T}) \big]
    \\ \equiv \Sigma(\mathbf{V}^{C},\mathbf{k}) + \Sigma_{\mathrm{sup}}(\mathbf{V}_{\mathcal T}^{C}).
    \label{eq:SC}
    \end{gathered}
\end{equation}
The clamped outputs $\mathbf{V}_{\mathcal T}^{C}$ are determined by relaxation, settling between their free values and the reservoir values according to the relative strengths of the network and supervisor responses. The free phase corresponds to the same configuration with the supervisor links closed:
\begin{equation}
    S^{F}(\mathbf{k}) = S^{C}(\mathbf{k})\big|_{\mathbf B_t=\mathbf 0,\; \forall t\in\mathcal T}.
\end{equation}
In both phases, the steady state is therefore stationary with respect to the same unconstrained node potentials:
\begin{equation}
    \left.\nabla_{\mathbf V_{\mathcal U}}\big[\Sigma(\mathbf V,\mathbf k)+\Sigma_{\mathrm{sup}}(\mathbf V_{\mathcal T})\big]\right|_{\mathbf V=\mathbf V^{s}}=\mathbf 0,
    \label{eq:mep_free_phase1}
\end{equation}
where \(s\in\{C,F\}\) and \(\Sigma_{\mathrm{sup}}\equiv0\) in the free phase. At interior nodes this condition reproduces flux conservation, while at a target node in the clamped phase it balances the net flux leaving the node through the network against the flux supplied by its supervisor link. Since \(\Sigma_{\mathrm{sup}}\ge0\), the clamped minimum cannot lie below the free one, and their difference defines the \emph{excess entropy production}:
\begin{equation}
    \mathcal{J}(\mathbf{k})
    =
    S^C(\mathbf{k}) - S^F(\mathbf{k})\ge0.
    \label{eq:loss_phase3}
\end{equation}
Separating the clamped minimum into its two contributions gives
\begin{equation}
    \mathcal J(\mathbf k) = \big[\Sigma(\mathbf V^C,\mathbf k)-\Sigma(\mathbf V^F,\mathbf k)\big] + \Sigma_{\mathrm{sup}}(\mathbf V^C_{\mathcal T}),
    \label{eq:J_split}
\end{equation}
in which both terms are nonnegative: the first because $\mathbf V^F$ minimizes $\Sigma$ over all configurations with the same inputs, $\mathbf V^C$ among them, and the second by the second law. Hence $\mathcal J$ vanishes only when the clamped outputs sit at their targets. Opening the supervisor links then drives no dissipative flux, so $\mathbf V^C$ is also a free steady state, which for a connected network with positive-definite edge matrices is unique. Thus $\mathbf V^C=\mathbf V^F$, and $\mathcal J=0$ if and only if the free outputs coincide with their targets.
Learning therefore amounts to minimizing $\mathcal J$ through the parameters $\mathbf k$, which requires its gradient $\nabla_{\mathbf k}\mathcal J$. Applying the chain rule to either phase separates the derivative into a state-response term and the explicit dependence of entropy production on the parameter:
\begin{equation}
\frac{dS^s}{dk_\mu}
=
\sum_{i\in\mathcal U\cup\mathcal I}\left\langle
\left.\nabla_{\mathbf v_i}\big(\Sigma+\Sigma_{\mathrm{sup}}\big)\right|_{\mathbf V^s},\,
\frac{d\mathbf v_i^s}{dk_\mu}
\right\rangle
+
\left.
\frac{\partial\Sigma}{\partial k_\mu}
\right|_{\mathbf V=\mathbf V^s}.
\label{eq:envelope_general}
\end{equation}
The state-response term vanishes exactly: for $i\in\mathcal U$, which includes the target nodes, the first factor is zero by Eq.~\eqref{eq:mep_free_phase1}, and for the input nodes the second factor is zero because the prescribed potentials do not change with the parameters, $d\mathbf V_{\mathcal I}/dk_\mu=0$. The derivative of each minimized entropy production therefore reduces to its explicit dependence on the parameter, so that
\begin{equation}
\frac{dS^s}{dk_\mu}
=
\left.
\frac{\partial\Sigma}{\partial k_\mu}
\right|_{\mathbf V=\mathbf V^s},
\end{equation}
and therefore according to Eq.~\ref{eq:loss_phase3},
\begin{equation} \label{eq:gradient_phase4}
    \frac{\partial \mathcal{J}}{\partial k_\mu} = \sum_e \left[ \mathbf{x}_e^{C\intercal} \frac{\partial \mathbf{L}_e}{\partial k_\mu} \mathbf{x}_e^C - \mathbf{x}_e^{F\intercal} \frac{\partial \mathbf{L}_e}{\partial k_\mu} \mathbf{x}_e^F \right].
\end{equation}
Because \(\partial\mathbf L_e(\mathbf k)/\partial k_\mu\) vanishes for every edge except the one that carries \(k_\mu\), this sum reduces to a single edge, and each parameter's gradient is the difference between that edge's own entropy production in the clamped and free states. As a result, the local parameter gradient supplies the descent direction for an autonomous continuous-time learning rule,
\begin{equation}
\label{eq:learning_rule}
    \dot{k}_\mu = - \alpha \frac{\partial \mathcal{J}}{\partial k_\mu},
\end{equation}
where \(\alpha>0\) is the learning rate. When the parameters evolve slowly compared with the relaxation of both phases, \(\mathcal J\) depends on \(\mathbf k\) alone and is nonincreasing,
\begin{equation}
    \dot{\mathcal J}
    =
    \sum_\mu
    \frac{\partial \mathcal J}{\partial k_\mu}
    \dot{k}_\mu
    =
    - \alpha \left\| \nabla_{\mathbf{k}} \mathcal{J} \right\|^2 \le 0,
\end{equation}
so that it acts as a Lyapunov functional for learning. Restricting the updates to parameters for which every $\mathbf L_e$ remains positive semidefinite, as the second law requires, preserves this decrease, and the parameters approach constrained stationary points of $\mathcal J$, which do not necessarily satisfy $\mathcal J=0$. These results establish a local learning mechanism for near-equilibrium multi-physical networks governed by a quadratic entropy-production functional.

The convergence of learning is assessed by comparing the decrease of
\(\mathcal J\) with the target error, evaluated as the squared deviation of the
target nodes' free steady-state potentials from their prescribed values:
\begin{equation}
\boldsymbol{\mathcal E}=\frac{1}{2}\sum_{t\in\mathcal T}
\left[\mathbf D^{-1}\left(\mathbf v_t^{F}-\mathbf V_t^{*}\right)\right]^{\circ 2},
\label{eq:error}
\end{equation}
where each component of the scaled deviation is squared through the Hadamard
power, and $\mathbf D=\mathrm{diag}(V_a^{0})$ holds a
characteristic scale for each domain $a$, so that each component
$\mathcal E_a\in\boldsymbol{\mathcal E}$ measures the target error in one
domain.

To examine how local learning through Prigogine's principle is realized in
near-equilibrium networks, we simulate it in two settings. In a single-domain
network of chemical compartments, the temperatures of the pathways connecting
them are learned. In a multi-domain network of thermoelectric wires, the
electrical and thermal conductances are learned together with the reciprocal
coupling between the two domains.

\subsection{Single-Domain Learning}
\noindent
In the single domain, each edge supports only one thermodynamic force and one conjugate flux. In this case, the local Onsager matrix reduces to a scalar response coefficient, so that the general constitutive relation and local entropy-production within a single edge \(e\) become
\begin{equation}\label{eq:1D-flux}
J_e = \ell_e x_e,\quad \sigma_e = \ell_e x_e^2,
\end{equation}
where \(\ell_e\in\boldsymbol \ell\) and \(x_e\in \mathbf x\) represent the network's Onsager response and thermodynamic forces, respectively. The general contrastive rule therefore reduces to a local update of the scalar transport coefficient according to the difference between the clamped and free squared forces.

This reduced learning mechanism may be defined in any single-domain network within the linear regime assumed above, such as electrical, thermal, or hydraulic networks with tunable conductances. As a concrete chemical realization, let us consider a network of well-mixed chemical compartments held at a common temperature \(T_0\) and containing an ideal dilute chemical species with concentrations $c_i\in\mathbf c$, whose steady values depend on the temperatures $T_e\in\mathbf T$ of the pathways connecting them. The corresponding chemical potentials are
\begin{equation}
    \mu_i=\mu^\circ(T_0)+RT_0\ln a_i(\mathbf T),\quad a_i(\mathbf T)\simeq c_i(\mathbf T)/c^\circ.
\end{equation}
Neighboring compartments \(i\) and \(j\) are connected by exchange pathways \(e=(i,j)\) of length \(d_e\) that enable the reversible step \(\mathrm{S}_i \rightleftharpoons \mathrm{S}_j\), resulting in a chemical affinity:
\begin{equation}
    A_e(\mathbf T)=\mu_i-\mu_j\simeq RT_0\ln\left(\frac{c_i}{c_j}\right),
    \label{eq:arrhenius}
\end{equation}
which translates into a thermodynamic force \(x_e=A_e/T_0\). The temperature \(T_e\) of each pathway is set locally, for instance by heating the channel, and controls only its transport kinetics, so that for small affinities, $|A_e|\ll RT_0$, the net rate along the pathway is linear in the affinity with an Arrhenius rate coefficient:
\begin{equation}
    J_e(\mathbf T)\simeq\frac{\gamma_e(T_e)}{RT_0d_e}A_e,\quad
    \gamma_e(T_e)=\gamma_0\exp\left(-\frac{E_a}{RT_e}\right).
\end{equation}
In accordance with \eqref{eq:1D-flux}, the local Onsager and kinetic terms become
\begin{equation}
    \ell_e(T_e,\,k_e)=T_0k_e(T_e),\quad k_e(T_e)=\frac{\gamma_e(T_e)}{RT_0d_e},
\end{equation}
respectively. The heat supplied to maintain the pathway temperatures produces entropy that does not depend on the concentrations, so it is identical in both phases and therefore cancels in \(\mathcal J\).

\begin{figure*}
\includegraphics[width=\textwidth]{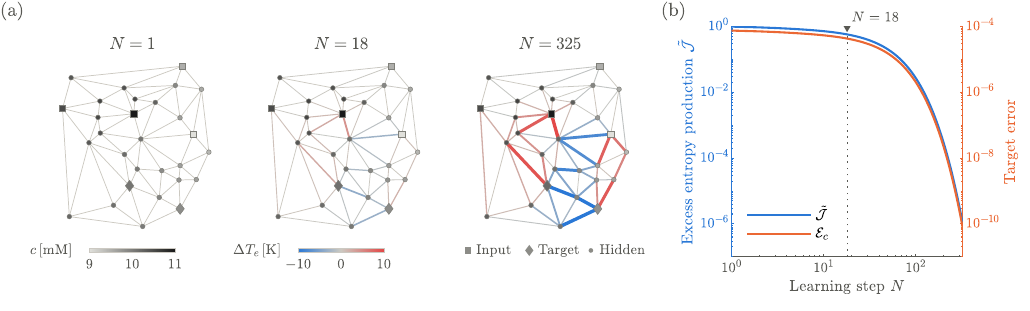}
\caption{Learning in a chemical network. (a)~Free steady states at learning steps $N=1$, 18, and 325. Squares mark the input compartments and diamonds the target compartments. Compartment colors show the concentration $c$, and pathway colors show the change of the pathway temperature $T_e$ since $N=1$, with line width growing with its magnitude. (b)~Excess entropy production $\tilde{\mathcal J}$, normalized by its initial value (left axis), and the free-state target error $\mathcal E_c$ (right axis). The dotted line marks the intermediate step shown in (a).}\label{fig:1}
\end{figure*}

To train the network, the input compartments are held at prescribed concentrations, while each target compartment \(t\in\mathcal T\) is connected through a valve of small permeability \(\beta_t\) to a reservoir at the target concentration \(c_t^{*}\). The valve carries the force \(x_t^s=(\mu_t-\mu_t^{*})/T_0\) and the flux \(J_t^s=\beta_t x_t^s\). The free phase is obtained with the valves closed, allowing the remaining concentrations to relax to a steady state \(\mathbf c^F\), and the clamped phase with the valves open, yielding a new steady state \(\mathbf c^C\) in which the target concentrations settle between their free values and \(c_t^{*}\). The excess entropy production then includes the dissipation of the valves:
\begin{equation}
\begin{gathered}
    \mathcal J(\mathbf T)=S^C-S^F,\\[3pt]
    S^C=\sum_e\sigma_e(\ell_e,\mathbf c^C)+\sum_{t\in\mathcal T}\beta_t\left(x_t^{s}\right)^2,\\[3pt]
    S^F=\sum_e\sigma_e(\ell_e,\mathbf c^F).
\end{gathered}
\end{equation}
Since \(T_e\) enters only the Onsager term of its own pathway, the learning rule~\eqref{eq:learning_rule} with the gradient~\eqref{eq:gradient_phase4} yields a local rule for each pathway temperature:
\begin{equation}\label{E:updating T_e}
    \dot T_e=-\frac{\alpha}{T_0}\,\frac{E_a}{RT_e^2}\,k_e
    \left[\left(A_e^C\right)^2-\left(A_e^F\right)^2\right].
\end{equation}
Each pathway therefore adjusts its temperature using only its own kinetics and the affinities across it in the free and clamped phases. To implement local learning in this setting, we consider a network of 29 compartments connected by 75 pathways, each initially at $T_e=T_0=298.15$~K [Fig.~\ref{fig:1}(a)]. Four input compartments are held at 9, 9.5, 10.5, and 11~mM, and the two target compartments are assigned concentrations $c_t^{*}=9.8$ and $10.2$~mM. Learning proceeds according to Eq.~\eqref{E:updating T_e} until the excess entropy production falls below $10^{-6}$ of its initial value. The resulting free steady states and learning curves are shown in Fig.~\ref{fig:1}.

As shown in Fig.~\ref{fig:1}(b), the excess entropy production and the target error decrease in proportion and nearly exponentially throughout learning, so that the network's own dissipation serves both as the learning signal and as the stopping criterion. Learning starts at the pathways adjacent to the targets, where the clamping perturbs the steady state, and spreads into the network [Fig.~\ref{fig:1}(a)]. In the trained network, most pathways have changed their temperature, by 7.6~K on average next to the targets compared with 0.7~K three pathways away. Through the Arrhenius dependence of Eq.~\eqref{eq:arrhenius}, these changes alter each rate coefficient $k_e$ by at most a factor of 1.6, up or down, so that the network learns by moderately retuning the kinetics of its existing pathways. Across domains, learning can also create coupling between them, as we show next.

\subsection{Multi-Domain Learning}
\label{sec:multi_domain_learning}
In the single-domain case, learning modifies direct coefficients, each associated with an individual force–flux pair. When each edge supports more than one thermodynamic domain, learning can also act on the reciprocal off-diagonal Onsager coefficients that transduce one process into another, so that an input applied in one domain can shape an output in a different domain.

\begin{figure*}
    \centering
    \includegraphics[width=1\linewidth]{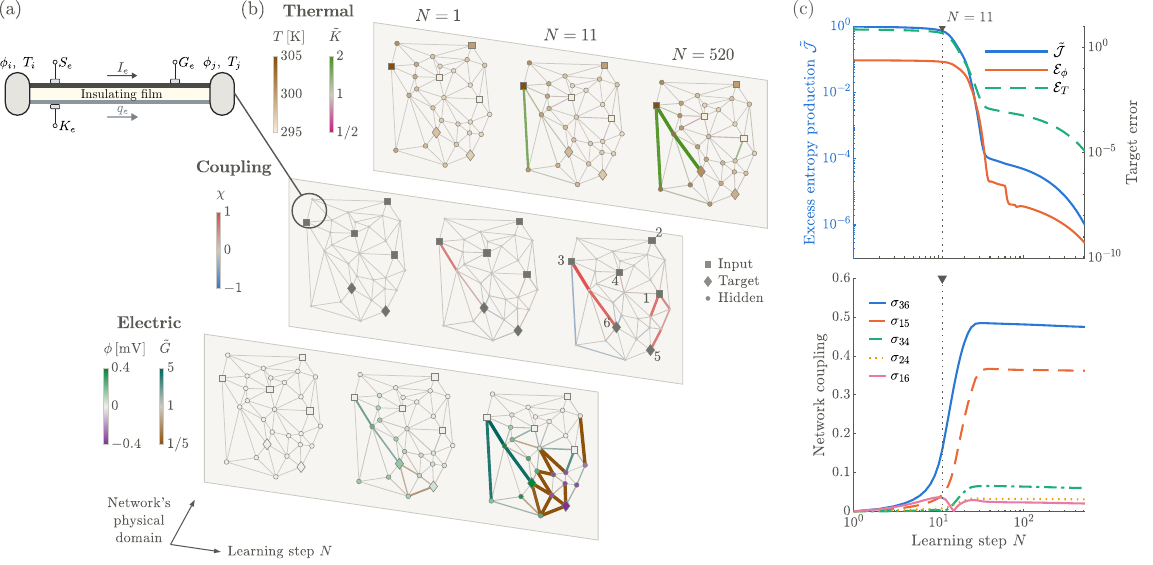}
\caption{Learning in a thermoelectric network. (a)~Gated electrothermal wire $e$ between nodes $i$ and $j$. A thermoelectric strand carries the current $I_e$, and an electrically insulated strand provides a parallel heat path; gates set $S_e$, $G_e$, and $K_e$. (b)~Free steady states at learning steps $N=1$, 11, and 520, drawn as electric (front), coupling (middle), and thermal (back) layers. Squares mark the input nodes and diamonds the target nodes, numbered 1--4 and 5--6. Node colors show the potential $\phi$ and the temperature $T$. Wire colors show the conductance ratios $\tilde G_e=G_e/G_e^{0}$ and $\tilde K_e=K_e/K_e^{0}$ relative to their initial values and, in the coupling layer, the degree of coupling $\chi_e$; wire width grows with the change in conductance and with $|\chi_e|$. (c)~Top: excess entropy production $\tilde{\mathcal J}$, normalized by its initial value (left axis), and the free-state target errors $\mathcal E_\phi$ and $\mathcal E_T$ (right axis). Bottom: canonical couplings $\sigma_{pq}$ of the network reduced to its boundary nodes, labeled by the two nodes carrying most of the electric current at the last step. The dotted line marks the intermediate step shown in (b).}
\label{fig:thermoelectric}
\end{figure*}

To demonstrate this learning process, let us consider a network of thermoelectric wires interconnected by nodes with both electric potentials and temperatures as state variables. Each wire comprises two electrically insulated strands connected in parallel between the same nodes [Fig.~\ref{fig:thermoelectric}(a)]. The first is a thermoelectric strand, such as a conducting polymer, whose doping level and conducting cross-section, set by electrochemical and depletion gates, determine its electrical conductance and Seebeck coefficient~\cite{Bubnova2012, yanagi2014tuning}. The second is a layered crystal that conducts heat only, whose thermal conductance is tuned reversibly by ion intercalation~\cite{Sood2018,Cho2014}. These gates provide slowly adjustable, locally controlled coefficients, analogous to the gate-tuned conductances of transistor-based learning networks~\cite{Dillavou2024}. 

Consistently with the linear regime assumed above, we evaluate the transport coefficients and temperature prefactors at the uniform reference equilibrium temperature $T_0$. For a wire $e$ connecting nodes $i$ and $j$, with the electric potential difference $\Delta \phi_e = \phi_i - \phi_j$ and temperature difference $\Delta T_e = T_i - T_j$, the electric and thermal thermodynamic forces are collected as
\begin{equation}
\label{eq:2D force}
    \mathbf x_e = \begin{bmatrix}
        x_e^E & x_e^T
    \end{bmatrix}^\intercal \approx 
    \begin{bmatrix}
        \frac{\Delta\phi_e}{T_0} & \frac{\Delta T_e}{T_0^2}
    \end{bmatrix}^\intercal.
\end{equation}
Accordingly, the edge's thermodynamic flux vector $\mathbf J_e$ is composed of the current $I_e$ and heat rate $q_e$, which are governed by the linear thermoelectric transport laws:
\begin{equation}
\label{eq:2D-flux}
    \mathbf J_e = \begin{bmatrix}
        I_e\\q_e
    \end{bmatrix} = \begin{bmatrix}
        G_e\left(\Delta\phi_e+S_e\Delta T_e\right)\\
        K_e\Delta T_e + \Pi_e I_e
    \end{bmatrix},
\end{equation}
where \(G_e\) and \(K_e\) are the electrical and thermal conductances of edge \(e\), respectively, while \(S_e\) and \(\Pi_e\) are its Seebeck and Peltier coefficients. Using the Kelvin relation $\Pi_e=S_eT_0$, the thermoelectric form of Onsager reciprocity, Eqs.~\eqref{eq:2D force} and \eqref{eq:2D-flux} give the edge’s local Onsager matrix
\begin{equation}\label{eq:2D onsager}
    \mathbf L_e\left(\mathbf \Theta_e\right) =
    \begin{bmatrix}
        G_eT_0 & G_eS_eT_0^2\\
        G_eS_eT_0^2 & K_eT_0^2 + S_e^2G_eT_0^3
    \end{bmatrix},
\end{equation}
where \(
\mathbf\Theta_e=
\begin{bmatrix}
G_e & K_e & S_e
\end{bmatrix}^{\intercal}\) collects the wire's trainable parameters, consisting of its electrical and thermal conductances and Seebeck coefficient, for which the edge's entropy production \eqref{eq:entropy prod} is
\begin{equation}
    \sigma_e\left(\mathbf \Theta_e,\,\mathbf\Phi_e\right) = \frac{1}{T_0}\left[G_e
\left(\Delta\phi_e+S_e\Delta T_e\right)^2
+
\frac{K_e}{T_0}\left(\Delta T_e\right)^2\right],
\end{equation}
where \(\mathbf \Phi_e\) denotes the state variables associated with wire \(e\). The associated Onsager matrix \eqref{eq:2D onsager} is positive semidefinite for nonnegative electrical and thermal conductances and positive temperature, thus naturally maintaining nonnegative entropy production for any value of the Seebeck coefficient. In the proposed wires, the charge carriers of the thermoelectric strand also carry heat, so the Wiedemann--Franz law further imposes $K_e\geq\mathcal L T_0G_e$, with $\mathcal L$ the Lorenz number. The strength of each wire's thermoelectric coupling is measured by the degree of coupling of its Onsager matrix~\cite{KedemCaplan1965},
\begin{equation}
\label{eq:coupling}
    \chi_e=\frac{(\mathbf L_e)_{12}}{\sqrt{(\mathbf L_e)_{11}(\mathbf L_e)_{22}}}=S_e\sqrt{\frac{G_eT_0}{K_e+S_e^2G_eT_0}},
\end{equation}
which shares the sign of $S_e$ and is bounded to $|\chi_e|\leq1$ by positive semidefiniteness. To train the network, prescribed electric potentials and temperatures are imposed at selected input nodes by voltage sources and thermal reservoirs. Each target node $t\in\mathcal T$ is connected to a voltage source at $\phi_t^{*}$ through a resistor of conductance \(G_s\) and to a heat bath at $T_t^{*}$ through a thermal contact of conductance \(K_s\). Neither supervisor link carries a thermoelectric coupling, so that the target node's supervisor matrix is $\mathbf B_t=\mathrm{diag}(G_sT_0,\,K_sT_0^2)$. The excess entropy production then follows from Eqs.~\eqref{eq:SC} and \eqref{eq:loss_phase3}, with the wire contributions $\sigma_e$ above and the supervisor dissipation
\begin{equation}
    \Sigma_{\mathrm{sup}}=\frac{1}{T_0}\sum_{t\in\mathcal T}\Big[G_s\big(\phi_t-\phi_t^{*}\big)^2+\frac{K_s}{T_0}\big(T_t-T_t^{*}\big)^2\Big].
\end{equation}
Since \(\boldsymbol\Theta_e\) enters only the Onsager matrix of its own wire, the learning rule~\eqref{eq:learning_rule} with the gradient~\eqref{eq:gradient_phase4} yield
\begin{equation}
\label{eq:coupled_learning_rule}
\dot{\boldsymbol{\Theta}}_e
=-\frac{\boldsymbol{\alpha}}{T_0^2}
\begin{bmatrix}
(\Delta\phi_e+S_e\Delta T_e)^2T_0\\[3pt]
(\Delta T_e)^2\\[3pt]
2G_e(\Delta\phi_e+S_e\Delta T_e)\Delta T_e\,T_0
\end{bmatrix}_F^C.
\end{equation}
Within each learning step, the trainable parameters are held fixed while the potentials and temperatures relax, with the supervisor links disconnected in the free phase and connected in the clamped phase. The resulting steady states follow from conservation of electric current and heat at every unconstrained node.

To quantify the electrothermal coupling learned by the network as a whole, rather than by its individual wires, we consider its boundary nodes $\mathcal P=\mathcal I\cup\mathcal T$, through which it exchanges charge and heat with its surroundings in either phase. With the remaining nodes relaxed to their steady state, Kron reduction~\cite{dorfler2012kron} eliminates them, leaving an effective Onsager matrix $\mathbb L$ that relates the potentials and temperatures at the boundary nodes to the charge and heat currents entering through them. Normalizing its electrothermal block by the direct electric and thermal blocks, as in Eq.~\eqref{eq:coupling}, defines the network's canonical couplings as the singular values of $\mathbb L_{EE}^{-1/2}\,\mathbb L_{ET}\,\mathbb L_{TT}^{-1/2}$, with the inverse roots restricted to the nonzero modes. Each canonical coupling lies in $[0,1]$ and describes an independent channel through which temperature differences at the boundary nodes drive electric currents and, reciprocally, potential differences drive heat currents. We denote each channel's coupling by $\sigma_{pq}$, where $p$ and $q$ are the two boundary nodes that carry most of its electric current at the end of training. Together, these couplings measure the network's capacity, set by its parameters alone, for electrothermal conversion.

To demonstrate learning across domains, we consider the same graph as in Fig.~\ref{fig:1}, now with each edge realized as the gated electrothermal wire of Fig.~\ref{fig:thermoelectric}(a). The four input nodes are electrically grounded and held at 295, 300, 305, and 295~K, and the two target nodes are assigned potentials $\phi_t^{*}=\mp0.5$~mV and temperatures $T_t^{*}=T_0\mp1$~K, with $T_0=300$~K. To observe electrothermal coupling emerge through learning, all Seebeck coefficients are initially set to zero, so that the network begins as two uncoupled transport networks and any coupling in the trained network arises from learning alone. Each wire updates its parameters locally according to Eq.~\eqref{eq:coupled_learning_rule}, using only the potential and temperature differences across it in the two phases, until the excess entropy production falls below $10^{-6}$ of its initial value. The resulting free steady states and learning curves are shown in Figs.~\ref{fig:thermoelectric}(b) and~\ref{fig:thermoelectric}(c).

As shown in Fig.~\ref{fig:thermoelectric}(b), the target potentials are initially zero, and heat conduction alone sets the target temperatures below both targets. During the first learning stage, several wires along the paths between the inputs and the targets acquire couplings of either sign, which give rise to the target potentials and to three growing canonical couplings. Meanwhile, the thermal conductances set the temperature differences across the coupled wires, which drive their thermoelectric voltages, and the electrical conductances set how these voltages divide across the network. As these couplings strengthen, two channels come to dominate: $\sigma_{36}$, connecting the hottest input to the warmer target of positive potential, and $\sigma_{15}$, connecting the coldest input to the cooler target of negative potential. As these channels form around $N\approx11$, the rate at which the excess entropy production decreases grows about 25-fold, and by $N\approx30$, when $\sigma_{36}\approx0.48$ and $\sigma_{15}\approx0.36$, it and both target errors have fallen by about three orders of magnitude [Fig.~\ref{fig:thermoelectric}(b) and (c)]. In the final learning stage, the canonical couplings and most wire parameters remain nearly constant, and the remaining changes concentrate in two uncoupled wires adjacent to the inputs, which become electrically disconnected. The excess entropy production and both target errors then decrease in proportion and exponentially, about 60 times more slowly than at the peak, until the stopping threshold at $N=520$. In the trained network, the coupling is confined to a minority of wires, which form paths of opposite sign between the inputs and the targets. Throughout learning, the Joule heat remains below $0.4\%$ of the heat flow, consistent with the linear regime. Thermoelectric conversion between the inputs and the targets thus emerges from local updates alone.
\section{Conclusion}
We have shown that local supervised learning in near-equilibrium physical networks can be derived directly from linear irreversible thermodynamics through Prigogine’s principle of minimum entropy production. Defining the learning objective as the excess entropy production between the free and clamped steady states, with targets imposed through passive dissipative supervisor links, yields a gradient with respect to each trainable parameter that depends exclusively on local quantities in the two states. The resulting learning rule is decentralized and, under a separation of timescales between physical relaxation and parameter evolution, monotonically decreases the learning objective. Since entropy production incorporates the reciprocal Onsager terms, the framework encompasses learning both within and between physical domains.

The numerical demonstrations illustrate these two forms of learning. In the chemical network, the proportional decrease in excess entropy production and target error establishes the former as a measure of learning progress, while the network reaches its prescribed targets through moderate adjustments to the kinetics of its pathways. In the thermoelectric network, learning establishes electrothermal coupling between initially uncoupled transport domains. The emergence of two dominant canonical coupling channels coincides with a substantial acceleration of learning, demonstrating how local parameter updates can organize transport and transduction at the network scale. Thus, learning can establish a functionality absent from the initial network, rather than merely modify an existing one.

The present formulation relies on linear transport near equilibrium, reciprocal couplings, and the ability of individual elements to adjust their transport parameters according to local thermodynamic quantities. Extending the framework beyond linear response, examining learning across multiple input–target examples, and developing physical elements that intrinsically implement the proposed learning rule constitute natural directions for future research. More broadly, the thermodynamic formulation provides a common foundation for supervised learning across dissipative physical processes, opening a route toward materials that autonomously adapt not only transport within individual physical domains but also the interactions between them.
\bibliographystyle{ieeetr}
\bibliography{reference}
\end{document}